\documentclass[aps,prc,reprint,twocolumn,superscriptaddress,nofootinbib,floatfix]{revtex4-2}
\usepackage{graphicx,epsfig}
\usepackage{amsfonts}
\usepackage{amsmath}
\usepackage{amssymb}
\usepackage{braket}
\usepackage{multirow}
\usepackage{commath}
\usepackage{orcidlink}
\usepackage{subfigure}
\usepackage{xcolor}
\usepackage{hyperref}
\hypersetup{colorlinks=true,
            linkcolor=blue,
            anchorcolor=blue,
            citecolor=blue}

\newcommand{\Nuc}[2]{\ensuremath{^{#1}\mathrm{#2}}}

\makeatletter
\renewcommand\subsubsection{\@startsection{subsubsection}{3}{\z@}%
  {.8cm \@plus1ex \@minus .2ex}{.9cm}{\normalfont\small\itshape\centering}}
\makeatother

\newif\ifflags
\flagstrue

\begin{document}
\title{Simulation of $^6$Be, $^8$He and $^{18}$O in Noisy Digital Quantum Hardware}

\author{Arnau Morón \orcidlink{0009-0009-5864-0397}}
\email{amoron@fqa.ub.edu}
\affiliation{
 Departament de Física Quàntica i Astrofísica, Universitat de Barcelona, Martí i Franqués 1, 08028 Barcelona, Spain}
\affiliation{
Institut de Ciències del Cosmos, Universitat de Barcelona, Martí i Franqués 1, 08028 Barcelona, Spain}

\author{Emanuele Costa \orcidlink{0000-0002-9830-3119}}
\email{emanuele.costa@bsc.es}
\affiliation{Barcelona Supercomputing Center, 08034 Barcelona, Spain}

\author{Joan Ainaud-Fondevila \orcidlink{0009-0007-9767-8254}}
\email{joan.ainaud@fqa.ub.edu}
\affiliation{
 Departament de Física Quàntica i Astrofísica, Universitat de Barcelona, Martí i Franqués 1, 08028 Barcelona, Spain}
\affiliation{
Institut de Ciències del Cosmos, Universitat de Barcelona, Martí i Franqués 1, 08028 Barcelona, Spain}

\author{Kerman Gallego-Lizarribar \orcidlink{0009-0002-1853-4660}}
\email{kgallego@fqa.ub.edu}
\affiliation{
 Departament de Física Quàntica i Astrofísica, Universitat de Barcelona, Martí i Franqués 1, 08028 Barcelona, Spain}
\affiliation{
Institut de Ciències del Cosmos, Universitat de Barcelona, Martí i Franqués 1, 08028 Barcelona, Spain}

\author{Javier Menéndez \orcidlink{0000-0002-1355-4147}}
\email{menendez@fqa.ub.edu}
\affiliation{
 Departament de Física Quàntica i Astrofísica, Universitat de Barcelona, Martí i Franqués 1, 08028 Barcelona, Spain}
\affiliation{
Institut de Ciències del Cosmos, Universitat de Barcelona, Martí i Franqués 1, 08028 Barcelona, Spain}

\author{Arnau Rios \orcidlink{0000-0002-8759-3202}}
\email{arnau.rios@fqa.ub.edu}
\affiliation{
 Departament de Física Quàntica i Astrofísica, Universitat de Barcelona, Martí i Franqués 1, 08028 Barcelona, Spain}
\affiliation{
Institut de Ciències del Cosmos, Universitat de Barcelona, Martí i Franqués 1, 08028 Barcelona, Spain}


\begin{abstract}
Simulating nuclear structure on current quantum hardware requires shallow circuits and careful treatment of noise. We perform nuclear shell model simulations for nuclei with only protons or neutrons in the valence space using a pair encoding, which halves the number of qubits needed and greatly simplifies the representation of two-nucleon interactions. We use the ADAPT variational quantum eigensolver algorithm and run our simulations at the IonQ Forte trapped-ion and the Qmio superconducting processors. For the latter, we implement readout-error and basis averaging error mitigation techniques. We prepare the ground state with the greedy gradient-free approach, and measure the energy with a single computational-basis measurement plus a sign measurement in a rotated basis. In both platforms, our results for the ground-state energy of \Nuc{6}{Be} show a relative error of less than $0.5\%$ with respect to the exact result. For \Nuc{8}{He} and \Nuc{18}{O}, we reach relative errors of $5.6\%$ and $3.3\%$, respectively. Overall, we find that hardware noise, rather than shot noise, limits the accuracy. The main errors we experience modify the orbitals occupied by the nucleon pairs, do not conserve nucleon number, and flip the sign of some energy contributions. 
\end{abstract}

\maketitle

\section{Introduction}
\label{sec:intro}

Atomic nuclei are complex quantum many-body systems governed by the strong nuclear force. The nuclear shell model (NSM)~\cite{Caurier_2005,Otsuka2020,Brown1988} is one of the most successful theoretical frameworks to describe nuclear structure, from magic numbers and shell evolution, to energy spectra,  electromagnetic transitions and $\beta$ decays~\cite{Nowacki:2021fjw,Leoni:2024ivw,Gomez-Cadenas:2023vca}. However, solving the NSM requires diagonalizing the Hamiltonian in a many-body configuration space with a dimension that scales combinatorially. For many medium and most heavy nuclei, exact diagonalization exceeds the memory and computational limits of even the most powerful classical supercomputers.

In this scenario, quantum computing arises as a potential solution to this bottleneck~\cite{Feynman1982, Quantum_computing_with_and_for_many-body_physics}. By mapping the nucleon degrees of freedom directly onto the physical qubits of a quantum processor, the memory requirements scale linearly with the size of the valence space, rather than combinatorially. This fundamental computational advantage promises to extend NSM calculations to regions of the nuclear chart currently inaccessible to classical methods~\cite{Cloud_computing_nucleus, Solving_nuclear_structure_problems_ith_ADAPT, Topical_issue_on_quantum_computing_in_low-energy_nuclear_theory}.

Two main types of algorithms are typically explored to prepare nuclear states on quantum digital hardware. First, time-evolution approaches, such as digital quantum annealing~\cite{COSTA_Annealing_full_fermionic, COSTA2026140042}, rely on the adiabatic theorem to slowly evolve a simple, easily preparable initial state into the ground state of the target nuclear Hamiltonian. Alternatively, hybrid variational algorithms, particularly the variational quantum eigensolver (VQE) and its variants~\cite{Peruzzo2014, McClean_2016,  Grimsley2019, Tang_2021, Greedy_gradient_free_ADAPT, QEB-ADAPT, Strategies_UCC}, distribute the computational workload between a classical computer and a digital quantum processor to iteratively build parametrized wavefunctions that minimize the energy of the nucleus~\cite{Siwach:2021tym, Stetcu:2021cbj, Kiss:2022cpt, PerezObiol2023,Neutron-drip-line, Shell-model-study-of-58Ni-using-quantum-computing-algorithm, Zhang:2025excited, yoshida2026bridgingquantumcomputingnuclear, Comparison_of_vqe_in_light_nuclei, Gu:2025yww, Perez-Obiol:2024vjo, Kardashin:2026hes, Sarma:2026lnq}.

Despite the theoretical power of these algorithms, current quantum devices are of limited scale and noisy~\cite{Preskill_2018, ionq_forte_system, qmio}. While supporting a modest number of qubits, they suffer from limited coherence times, imperfect gate operations, and significant readout errors that degrade the quantum state during execution. This is relevant for nuclear many-body calculations because the deeply correlated nature of the nuclear wavefunction typically requires deep circuits~\cite{PerezObiol2023, Comparison_of_vqe_in_light_nuclei, yoshida2026bridgingquantumcomputingnuclear, Shell-model-study-of-58Ni-using-quantum-computing-algorithm, Neutron-drip-line, Siwach:2021tym, Kiss:2022cpt, Stetcu:2021cbj, Zhang:2025excited, Gu:2025yww, Perez-Obiol:2024vjo, Sarma:2026lnq, Kardashin:2026hes}. Consequently, using current hardware demands optimized quantum circuits, noise-resilient execution strategies and robust error mitigation techniques. 

\begin{figure*}
  \centering
  \includegraphics[width=0.9\textwidth]{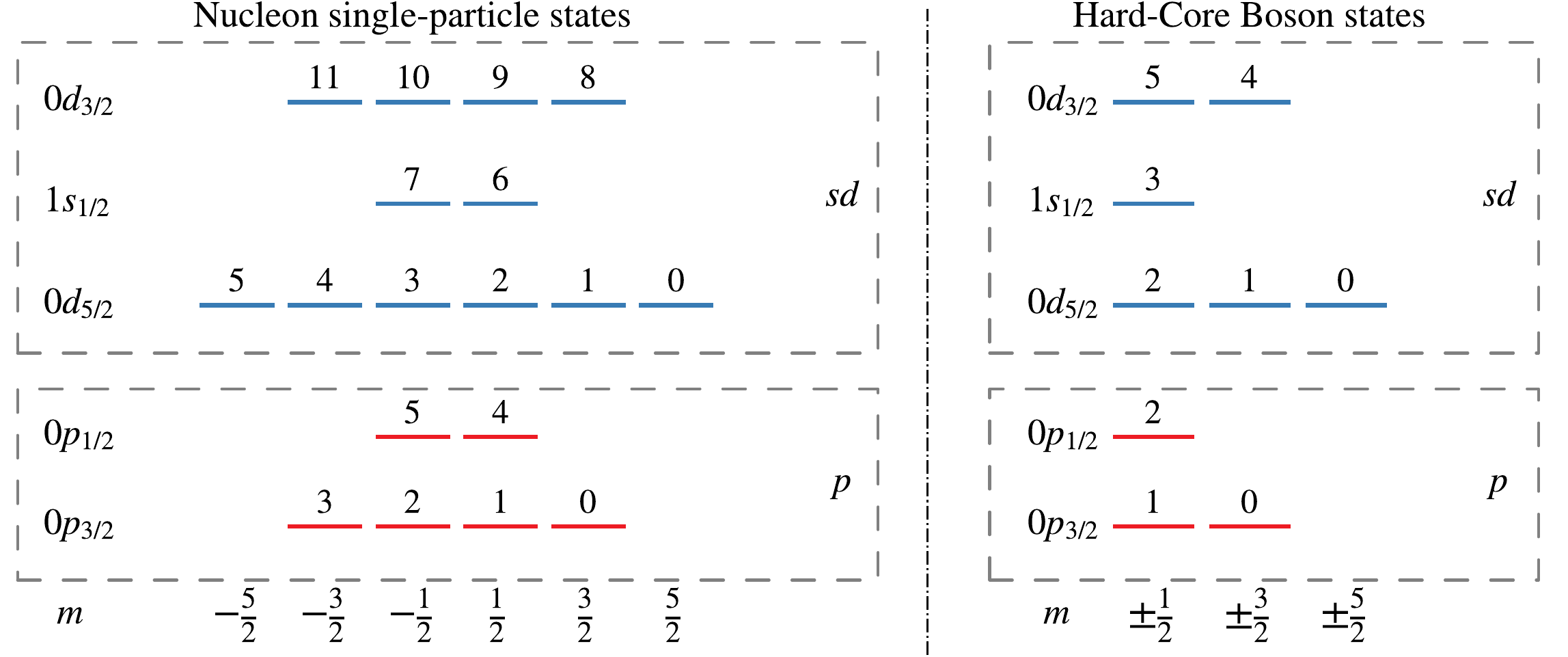}
  \caption{Single-particle states, labelled by $nl_j$ and $m$, in the $p$- (bottom boxes, red states) and $sd$-shell (top boxes, blue states) valence spaces. The left panel displays nucleon single-particle states, whereas the right panel shows the corresponding hard-core boson states, formed by nucleon pairs with opposite magnetic quantum numbers, $\pm m$. The numbers indicate the ordering of the corresponding qubit encoding.}
  \label{fig:hcb_states}
\end{figure*}

In this work, we address these challenges by simulating light nuclei in two distinct architectures with very different error rates: IonQ trapped-ion processors~\cite{ionq_forte_system} and the Qmio superconducting processor at CESGA~\cite{qmio}. To do so, we use a pair encoding where nucleons pair with their time-reversed partner to form a hard-core boson (HCB)~\cite{COSTA2026140042, yoshida2026bridgingquantumcomputingnuclear}. This greatly simplifies the representation of the nuclear interaction, which becomes local, and halves the number of required qubits. Then, we obtain the ground state with the greedy gradient-free (GGF) ADAPT-VQE~\cite{Greedy_gradient_free_ADAPT}, which fixes each parameter from an exactly reconstructed energy landscape. At the core of our approach is the $Z$-basis reconstruction of the energy, a form of computational-basis sampling~\cite{Comp_basis_sampling} that extracts the magnitudes of all energy contributions from a single computational-basis measurement and only takes signs from rotated circuits. We combine this with readout-error mitigation, particle-number post-selection, and $X$/$Y$-basis averaging. Our analysis investigates how hardware errors degrade quantum execution, in particular on energy measurements and ADAPT operator selection. 
We provide open-source code for the implementation of the algorithms, the post-processing of the hardware results and further details of the implementation and executions in a GitHub repository~\cite{Moron2026zenodo}.

This article is organized as follows. Section~\ref{sec:hcb} introduces the NSM and the pair HCB encoding, and then Sec.~\ref{sec:ggf} introduces the GGF-ADAPT-VQE quantum algorithm. In Sec.~\ref{sec:measurement} we describe the energy measurement and the $Z$-basis reconstruction, while in Sec.~\ref{sec:mitigation} we deal with the mitigation of hardware noise and the associated quantum resources. Section~\ref{sec:results} presents and analyzes the hardware results. Finally, Sec.~\ref{sec:conclusions} summarizes our conclusions and gives an outlook for future work.

\section{Nuclear shell model}
\label{sec:hcb}
The NSM describes nuclei based on interacting valence nucleons outside an inert core~\cite{Caurier_2005, Otsuka2020, Brown1988}. Figure~\ref{fig:hcb_states} (left panel) shows the single-particle states in the two valence spaces used in this work: the $p$ shell ($0p_{3/2}$ and $0p_{1/2}$ orbitals), where we use the Cohen-Kurath Hamiltonian~\cite{COHEN19651}, and the $sd$ shell ($0d_{5/2}$, $1s_{1/2}$ and $0d_{3/2}$ orbitals), where we use the USDB Hamiltonian~\cite{BrownRichter2006}. The general form of these effective Hamiltonians reads,
\begin{equation}
\hat H_{\text{eff}}= \sum_\alpha \epsilon_\alpha\, \hat a^\dagger_\alpha\hat a_\alpha +\frac{1}{4} \sum_{\alpha\beta\gamma\delta} \overline{\nu}_{\alpha\beta\gamma\delta}\,\hat a^\dagger_\alpha\hat a^\dagger_\beta\hat a_\delta\hat a_\gamma\, ,
  \label{eq:Heff}
\end{equation}
where $\epsilon_\alpha$ is the single-particle energy of the state $\alpha$, and $\overline{\nu}_{\alpha\beta\gamma\delta} = \langle\alpha\beta|\nu|\gamma\delta\rangle - \langle\alpha\beta|\nu|\delta\gamma\rangle$ are the antisymmetrized two-body matrix elements. Operators $a^\dagger_\alpha$ and $a_\alpha$ create and annihilate a nucleon, respectively, in single-particle state $\alpha$, defined by the principal quantum number $n$, the orbital angular momentum $l$, and the total angular momentum $j$ with projection $m$, for neutrons and protons. Figure~\ref{fig:hcb_states} uses the spectroscopic notation $nl_j$.

\subsection{Nucleon pairs: hard-core bosons}

Pairing correlations between nucleons occupying the same $nl_j$ orbitals with opposite projections $m$ and $-m$ play a central role in nuclear structure~\cite{Bohr_Mottelson}. Following Refs.~\cite{COSTA2026140042, yoshida2026bridgingquantumcomputingnuclear}, we exploit this feature by projecting $\hat H_{\text{eff}}$ onto the pair subspace, where occupied $\pm m$ single-particle states are paired, so that they become the HCB degrees of freedom. Figure~\ref{fig:hcb_states} (right panel) illustrates the HCB states, which are half of the original nucleon ones: 3 in the $p$ shell, and 6 in the $sd$ shell.

The HCB Hamiltonian, $\hat H_Q=\mathbb Q\,\hat H_{\text{eff}}\,\mathbb Q$~\cite{COSTA2026140042, yoshida2026bridgingquantumcomputingnuclear}, where $\mathbb Q$ is the projector into the pair subspace, becomes,
\begin{equation}
  \hat H_Q=\sum_{AB}g_{AB}\,\hat Q^\dagger_A\hat Q_B+\frac12\sum_{A\neq B}g^{AB}_{AB}\,\hat N_A\hat N_B\, ,
  \label{eq:HQ}
\end{equation}
with HCB creation, annihilation and number operators,
\begin{equation}
  \hat Q^\dagger_A=\hat a^\dagger_a\hat a^\dagger_{\tilde a}\,,\qquad
  \hat Q_A=\hat a_{\tilde a}\hat a_a\,,\qquad
  \hat N_A=\hat Q^\dagger_A\hat Q_A\, ,
  \label{eq:Qops}
\end{equation}
satisfying the HCB relations,
\begin{equation}
  \begin{aligned}
    [\hat Q_A,\hat Q^\dagger_B]=\delta_{AB}(1-2\hat N_A),\quad 
    [\hat Q_A,\hat Q_B]=[\hat Q^\dagger_A,\hat Q^\dagger_B] = 0\,.
  \end{aligned}
  \label{eq:hcb_comm}
\end{equation}
Here, the Latin indices ($a,\, b,\, c,\, d$) indicate states with positive magnetic quantum number, $m>0$, while $\tilde{a}$ corresponds to the state with opposite projection, $\tilde m\equiv -m$. The Hamiltonian coefficients are given by,
\begin{align}
  g_{AB}&= 2\epsilon_a\,\delta_{AB}+\overline\nu_{a\tilde a b\tilde b}\,,\label{eq:gAB}\\
  g^{AB}_{AB}&= \overline\nu_{abab}+\overline\nu_{\tilde a b\tilde a b}+\overline\nu_{a\tilde b a\tilde b}+\overline\nu_{\tilde a\tilde b\tilde a\tilde b}\,.\label{eq:gABAB}
\end{align}
We refer to the non-diagonal ($A\neq B$) one-body components as hopping terms. The two-body term of Eq.~\eqref{eq:HQ} represents a density-density interaction between HCBs in different states.

\subsection{Hard-core boson encoding}

The Fock occupation-number basis of HCB orbitals maps naturally onto a quantum computer~\cite{COSTA2026140042, yoshida2026bridgingquantumcomputingnuclear}. Figure~\ref{fig:hcb_states} (right panel) indicates this mapping, where each HCB state is assigned to one qubit, e.g. $A=0$ in the $p$ shell corresponds to the HCB pair with $m=\pm\frac{3}{2}$. For each qubit, the $\ket{1}_A$ and $\ket{0}_A$ states indicate whether the state is occupied or empty, respectively. Each many-body basis state is specified by which HCB states are occupied. 

We translate the operators accordingly: $\hat Q^\dagger_A$ transforms $\ket{0}_A \to \ket{1}_A$ and annihilates $\ket{1}_A$. Conversely, $\hat Q_A$ transforms $\ket{1}_A \to \ket{0}_A$ and annihilates $\ket{0}_A$. In terms of spin operators, we have,
\begin{equation}
  \begin{gathered}
  \hat Q^\dagger_A=\tfrac12(\hat X_A-i\hat Y_A)\,,\quad
  \hat Q_A=\tfrac12(\hat X_A+i\hat Y_A)\,.
  \end{gathered}
  \label{eq:qp_encoding}
\end{equation}
Since spin operators acting on different qubits commute, this mapping reproduces the bosonic commutation of pairs from Eq.~\eqref{eq:hcb_comm}. Unlike the commonly used Jordan-Wigner transformation~\cite{Jordan1928, Jordan-Wigner-revised}, this mapping is local. Similar encodings of nucleon or electron pairs into qubits have been used for the nuclear pairing Hamiltonian~\cite{Lacroix2020} and for paired-electron quantum chemistry~\cite{Elfving2021}.

Substituting Eq.~\eqref{eq:qp_encoding} into Eq.~\eqref{eq:HQ} maps the HCB Hamiltonian onto a qubit Hamiltonian expressed in terms of Pauli operators 
$\hat H_Q =\hat H_{\text{diag}}+\hat H_{\hat X\hat X+\hat Y\hat Y}$, 
such that
\begin{align}
   \hat H_{\text{diag}}&=\sum_A g_{AA}\,\hat N_A+\sum_{A<B}g^{AB}_{AB}\,\hat N_A\hat N_B\,,
  \label{eq:Hdiag}  \\
  \hat H_{\hat X\hat X+\hat Y\hat Y} &=\frac12\sum_{A<B}g_{AB}\left(\hat X_A\hat X_B+\hat Y_A\hat Y_B\right)\,,
  \label{eq:Hhop}
\end{align}
and the energy is the Hamiltonian expectation value,
\begin{align}
  E=&\sum_{A}g_{AA}\langle\hat N_A\rangle+\sum_{A<B}g^{AB}_{AB}\langle\hat N_A\hat N_B\rangle\nonumber\\
  &+\frac12\sum_{A<B}g_{AB}\langle\hat X_A\hat X_B+\hat Y_A\hat Y_B\rangle\, .
  \label{eq:energy_HCB}
\end{align}

\section{Greedy gradient-free ADAPT-VQE}
\label{sec:ggf}

To prepare the ground state of $\hat H_Q$ on a quantum computer, we use a VQE~\cite{Peruzzo2014, McClean_2016}, which relies on the variational principle for the trial wavefunction (ansatz) $\ket{\Psi(\vec\theta)}$~\cite{ring_schuck_1980},
\begin{equation}
  E_{\text{g.s.}}\leq E(\vec\theta) = \frac{\bra{\Psi(\vec\theta)}\hat H_Q\ket{\Psi(\vec\theta)}}{\braket{\Psi(\vec\theta)|\Psi(\vec\theta)}} .
  \label{eq:var_principle}
\end{equation}
The quantum processor prepares the trial state with a parametrized quantum circuit and measures its energy. The classical computer then updates the variational parameters $\vec\theta$ to minimize the energy. Repeating this quantum-classical loop until convergence yields the ansatz energy and the quantum circuit that prepares its wavefunction~\cite{Peruzzo2014, McClean_2016}.

The ADAPT-VQE~\cite{Grimsley2019} iteratively increases the complexity of the ansatz, starting from a simple reference state and a predefined operator pool, $\{ A_k, k=1, \cdots, K\}$, with $K$ operators. At a given layer $L$ of ADAPT, the ansatz is augmented with a sequence of $L$ unitary transformations from the operator pool,
\begin{equation}
    \ket{\Psi(\vec\theta)}= \prod_{k=1}^{L}e^{\theta_k\hat A_k}\ket{\text{ref}}\,.
  \label{eq:ansatz}
\end{equation}
At each layer, a single additional operator is appended to the ansatz. We take as reference state $\ket{\text{ref}}$ the lowest-energy Fock configuration. The operators $\hat A_k$  preserve the symmetries of the system, conserving particle number and total angular momentum projection. They are chosen to be anti-Hermitian as well, so that the exponentials in Eq.~\eqref{eq:ansatz} are unitary.

In the NSM, two-nucleon excitations are expected to dominate the ansatz~\cite{PerezObiol2023}. In the pair subspace, these dominant structures are absorbed into one-body HCB excitations~\cite{yoshida2026bridgingquantumcomputingnuclear},
\begin{equation}
  \hat T^q_p=\hat Q^\dagger_p\hat Q_q-\hat Q^\dagger_q\hat Q_p \,.
  \label{eq:HCB_operators}
\end{equation}
The operator $e^{\theta\,\hat T^q_p}$ acts as a Givens rotation in the $\{\ket{01},\ket{10}\}$ subspace~\cite{Elementary_gates, Kivlichan2018, Arrazola2022} of the qubits $p$ and $q$, 
\begin{equation}
  G(\theta)=\begin{pmatrix}
            1&0&0&0\\
            0&\cos\theta&-\sin\theta&0\\
            0&\sin\theta&\cos\theta&0\\
            0&0&0&1
            \end{pmatrix}\,.
  \label{eq:givens_gate}
\end{equation}

A key point of the method is the selection of the $\hat A_k$ operators. The standard ADAPT-VQE computes the energy gradient at $\theta_k=0$~\cite{Mitarai2018} for each operator in the pool, and selects the one with the largest absolute gradient~\cite{Grimsley2019}. The ansatz is subsequently optimised over all the available parameters. However, a large initial gradient for an operator does not guarantee that it is the optimal choice in terms of absolute energy reduction~\cite{Greedy_gradient_free_ADAPT, aychetclaisse2025quantumsimulationsgreensfunctions}. To address this limitation, we employ the GGF-ADAPT-VQE~\cite{Greedy_gradient_free_ADAPT}. This variant evaluates each operator based on the energy reduction achieved when its parameter is optimized independently. The operator that reaches the lowest energy is appended with its parameter fixed at that minimum, while the parameters of the previous layers are kept frozen.

To perform this selection, we reconstruct the complete energy landscape of each pool operator. 
Since the Hermitian generator satisfies $(i\hat A_k)^3=i\hat A_k$, the unitary $e^{\theta_k\hat A_k}$ can be expanded into a finite sum of trigonometric functions. The energy of $e^{\theta_k\hat A_k}\ket{\Psi_{k-1}}$ then reduces to a truncated Fourier series up to the second harmonic~\cite{Greedy_gradient_free_ADAPT, Nakanishi2020, Ostaszewski2021, Wierichs2022, aychetclaisse2025quantumsimulationsgreensfunctions},
\begin{align}
    E(\theta_k) &= a_0+c_1\cos\theta_k+s_1\sin\theta_k \nonumber \\
                &+c_2\cos2\theta_k+s_2\sin2\theta_k \,.
  \label{eq:landscape}
\end{align}
Since the energy at $\theta_k=0$ is already known from the previous layer, only four additional energy evaluations are needed to determine the five coefficients $\{a_0,\,c_1,\,s_1,\,c_2,\,s_2\}$ of each operator. We evenly sample the landscape at $\theta_k=\pm0.4\pi$ and $\pm0.8\pi$, referring to the circuits that sample the four angles as probe circuits. The minimum of the reconstructed landscape then selects the operator and fixes its parameter. In our implementation, 
the minimum of each reconstructed landscape is found numerically. Each GGF-ADAPT-VQE layer requires $1+4K$ energy evaluations, with $K$  the number of operators in the pool and the additional evaluation is for the energy at the predicted minimum.

The GGF-ADAPT approach avoids the full energy optimization of other ADAPT implementations, which typically requires many more energy evaluations and often struggles to converge over noisy energy landscapes~\cite{Comparison_of_vqe_in_light_nuclei}.  Moreover, it allows us to anticipate the total quantum resources before executing the algorithm on hardware, unlike gradient-based ADAPT-VQE approaches, whose multi-parameter optimization requires a number of evaluations that may not be known in advance; see Sec.~\ref{sec:cost}.

\section{Energy measurement and \texorpdfstring{$Z$}{Z}-basis reconstruction}
\label{sec:measurement}

A quantum computer provides access only to measurements in the computational $Z$ basis. The energy of Eq.~\eqref{eq:energy_HCB} contains diagonal terms, $\langle \hat N_A \rangle$, $\langle \hat N_A\hat N_B \rangle$, which can be read directly from these measurements, and hopping terms, $\langle \hat X_A\hat X_B+\hat Y_A\hat Y_B \rangle$, which require rotating the qubits to a different basis before measuring. Here, we first describe the standard strategy, that adds up the contributions measured in different bases, and then introduce the $Z$-basis reconstruction, which extracts all magnitudes from the computational basis and only takes the signs of the hopping terms from the rotated basis.

\subsection{Direct summation of different circuits}

The diagonal observables follow from occupation probabilities in the computational basis,
\begin{equation}
  \langle\hat N_A\rangle=P(1_A)\,,\qquad\langle\hat N_A\hat N_B\rangle=P(11_{AB})\,,
  \label{eq:exp_values_ocup_HCB}
\end{equation}
where $P(1_A)$ is the probability of measuring qubit $A$ in $\ket{1}$, and $P(11_{AB})$ that of measuring qubits $A$ and $B$ simultaneously in $\ket{1}$. Since commuting operators share a common eigenbasis, they can be measured simultaneously in a single circuit. 

However, the hopping terms of the HCB Hamiltonian do not commute with the diagonal ones, and must be measured from a separate quantum circuit. Since all $\hat X_A\hat X_B$ operators commute with each other, every hopping term can be obtained from a single circuit with all qubits rotated to the $X$ basis, and likewise for $\hat Y_A\hat Y_B$ in the $Y$ basis. Moreover, for states with a well-defined number of HCBs, $\langle\hat X_A\hat X_B\rangle=\langle\hat Y_A\hat Y_B\rangle$~\cite{yoshida2026bridgingquantumcomputingnuclear}. Therefore, the energy of Eq.~\eqref{eq:energy_HCB} can be estimated with just two circuits: one for the diagonal terms and one for the hopping terms. We refer to the evaluation that adds up the contributions of these two circuits as direct summation.

Evaluating each contribution relies on a finite number of projective measurements. Since for a Pauli string $\hat S_i$ a measurement can only return $\pm1$, its expectation value follows a Bernoulli-like distribution with variance $\sigma^2_{S_i}=1-\langle\hat S_i\rangle^2$~\cite{Comp_basis_sampling, Fermionic_marginal_constrains, Shot_noise_opt}. For a Hamiltonian with $M_P$ Pauli strings, $\hat H=\sum_i^{M_P}c_i\hat S_i$, and with $N_{\text{shots}, i}$ independent measurements shots for the $i$-th Pauli string, the statistical error of the energy is given by,
\begin{equation}
  \epsilon=\sqrt{\sum_{i=1}^{M_P}c_i^2\,\frac{\sigma^2_{S_i}}{N_{\text{shots},i}}}
  =\sqrt{\sum_{i=1}^{M_P}c_i^2\,\frac{1-\langle\Psi|\hat S_i|\Psi\rangle^2}{N_{\text{shots},i}}}\,.
  \label{eq:bernoulli_error}
\end{equation}
This error, in an ideal quantum computer, decreases with the number of shots. In real devices, however, the Hamiltonian evaluation is costly and $N_{\text{shots},i}$ cannot be increased at will~\cite{shots_time_bottleneck}. 

Importantly, the direct summation breaks the variational nature of the energy estimate. Each circuit contribution to estimate a Pauli string is statistically independent,
so the total energy is effectively assembled from slightly different sampled wavefunctions, and can fall below the exact value~\cite{Variational_lose}.

\subsection{$Z$-basis reconstruction of the hopping terms}
To avoid the error generated by combining measurements from independent circuits, we use a particular case of computational-basis sampling~\cite{Comp_basis_sampling}. This involves writing an expectation value in terms of the populations of the computational-basis states and the interference between them. 

In the two-qubit basis $\{\ket{00},\ket{01},\ket{10},\ket{11}\}$, the hopping observable only connects $\ket{01}_{AB}$ and $\ket{10}_{AB}$,
\begin{equation}
  \hat X_A\hat X_B+\hat Y_A\hat Y_B=
  \begin{pmatrix}
  0&0&0&0\\0&0&2&0\\0&2&0&0\\0&0&0&0
  \end{pmatrix}\,,
  \label{eq:XXYY_matrix}
\end{equation}
so, for a given state $\ket{\Psi}$, the only components that contribute to this operator have one HCB on qubits $A$ and $B$. We can decompose the state as
\begin{align}
  \ket{\Psi}=
  &\sum_k\big(\alpha_k\ket{01}_{AB}+ \beta_k\ket{10}_{AB}\big)\otimes\ket{k}+\ket{\phi},
  \label{eq:XXYY_wavefunction}
\end{align}
where $\ket{k}$ is the computational-basis state of the non-$AB$ qubits, and the $\ket{\phi}$ states have $00$ or $11$ on $AB$. Thus,
\begin{equation}
  \langle\hat X_A\hat X_B+\hat Y_A\hat Y_B\rangle  =2\sum_k\big(\alpha_k^*\beta_k+\beta_k^*\alpha_k\big)=4\sum_k \alpha_k\beta_k\,,
  \label{eq:hop_derivation}
\end{equation}
as all amplitudes are real because the ADAPT-VQE ansatz of Eq.~\eqref{eq:ansatz} is built from real Givens rotations acting on a computational-basis state. Therefore, the interference factor reduces to a magnitude, fixed by the computational-basis probabilities, $P(01_{AB},k)=\alpha_k^2$ and $P(10_{AB},k)=\beta_k^2$, and a sign, 
\begin{align}
  \langle\hat X_A\hat X_B&+\hat Y_A\hat Y_B\rangle_{Z\text{-rec}}\nonumber\\
  &=4\sum_k\text{sign}(k)\,\sqrt{P(10_{AB},k)\,P(01_{AB},k)} \,.
  \label{eq:zrec}
\end{align}
All the information about the magnitudes $P(10_{AB},k)$ is contained in a single $Z$-basis measurement, and only the signs remain to be determined in a rotated basis,
\begin{equation}
  \text{sign}(k)=\text{sign}\big\langle(\hat X_A\hat X_B+\hat Y_A\hat Y_B)\otimes\ket{k}\!\bra{k}\big\rangle_{\text{exp}} \,.
  \label{eq:sign_rec}
\end{equation}
Here, $\langle\cdot\rangle_{\text{exp}}$ denotes the expectation value measured experimentally on hardware.

By using Eq.~\eqref{eq:zrec}, the entire energy evaluation refers to a single experimentally sampled state, and the fluctuations of the diagonal and hopping contributions are correlated instead of adding up independently as in Eq.~\eqref{eq:bernoulli_error}. Therefore, we have,
\begin{align}
&E_{Z\text{-rec}}=\sum_{A}g_{AA}\,P(1_A)+\sum_{A<B}g^{AB}_{AB}\,P(11_{AB})\nonumber\\
&+2\sum_{A<B}g_{AB}\sum_k\text{sign}(k)\sqrt{P(10_{AB},k)\,P(01_{AB},k)} \nonumber \\
&\geq E_{\text{g.s.}} \,,
\label{eq:Erec}
\end{align}
if the signs of Eq.~\eqref{eq:sign_rec} are captured correctly. In practice, this assumption fails only when $\langle (\hat X_A\hat X_B+\hat Y_A\hat Y_B)\otimes\ket{k}\!\bra{k}\rangle$ is very small or when the circuit is severely degraded by hardware noise.

The statistical error of $E_{Z\text{-rec}}$ thus only comes from the fluctuations of the $Z$-basis probabilities and can be estimated as follows. We denote the bitstrings by $\ket{x}$ and write the state vector as $\ket{\Psi_{\text{sv}}}=\sum_x\psi_x\ket{x}$, with real amplitudes $\psi_x$ and probabilities $P_{\text{sv}}(x)=\psi_x^2$. Each shot returns a single bitstring, so the measured probabilities are frequencies obtained by counting how many times each bitstring appears. Each measured probability deviates from its state-vector value by a small fluctuation,
\begin{equation}
  P(x)=P_{\text{sv}}(x)+\delta P(x)\,.
  \label{eq:P_fluct}
\end{equation}
For many shots, the typical size of the fluctuation is the square root of its variance, 
\begin{align}
\delta P(x)\sim\sqrt{P_{\text{sv}}(x)/N_{\text{shots}}}\,.    
\label{eq:deltaP}
\end{align}
In addition, the fluctuations of different bitstrings are not independent: a bitstring that appears more often than expected leaves fewer counts for the others, bringing a negative correlation between them.

We now propagate these fluctuations through Eq.~\eqref{eq:Erec}. The diagonal terms are linear in the fluctuations, and involve the diagonal energy $E_{\text{diag}}(x)=\langle x|\hat H_{\text{diag}}|x\rangle$ of each bitstring $\ket{x}$. The hopping terms depend on the probabilities $P_{10}=P(10_{AB},k)$ and $P_{01}=P(01_{AB},k)$, which we expand around the state-vector values to second order in $\delta P\ll P_{\text{sv}}$ (always valid if $P_{\text{sv}}(x)\gg1/N_{\text{shots}}$),
\begin{align}
  E_{Z\text{-rec}}&\simeq{}E_{\text{sv}}
  +\sum_xE_{\text{diag}}(x)\,\delta P(x)\nonumber\\
  &+\sum_{A<B,k}g_{AB}\,\text{sign}(k)\left(\sqrt{\frac{P^{\text{sv}}_{01}}{P^{\text{sv}}_{10}}}\,\delta P_{10}+\sqrt{\frac{P^{\text{sv}}_{10}}{P^{\text{sv}}_{01}}}\,\delta P_{01}\right)\nonumber\\
  &-\frac{1}{4N_{\text{shots}}}\sum_{A<B,k}g_{AB}\,\text{sign}(k)\left(\sqrt{\frac{P^{\text{sv}}_{01}}{P^{\text{sv}}_{10}}}+\sqrt{\frac{P^{\text{sv}}_{10}}{P^{\text{sv}}_{01}}}\right) \,.
  \label{eq:Erec_expansion}
\end{align}
Here we have replaced the second-order term by its average according to Eq.~\eqref{eq:deltaP}.

In Eq.~\eqref{eq:Erec_expansion}, $E_{\text{sv}}$ is the energy of the state vector. The second and third terms are the statistical noise from the diagonal and hopping terms, respectively. They have zero mean and set the width of the distribution. Since they are driven by the same fluctuations $\delta P(x)$, in the $Z$-basis reconstruction they compensate each other. In contrast, in the direct summation approach the diagonal and hopping energies are measured in independent circuits, and their statistical error remains of order $1/\sqrt{ N_{\text{shots}}}$. The final term in Eq.~\eqref{eq:Erec_expansion}, of order $1/N_{\text{shots}}$, shifts the mean energy. 
Higher-order terms enter as $1/N_{\text{shots}}^2$. Having established the deviations in energy from the statistical uncertainties, we now turn to discussing errors associated to imperfect quantum hardware.




\section{Mitigation of hardware noise}
\label{sec:mitigation}

While shot noise arises from the probabilistic nature of finite sampling, executing quantum circuits on physical hardware introduces errors that corrupt the wavefunction. During the execution of the algorithm, gate imperfections and decoherence cause the quantum state to deviate from its ideal behaviour. Furthermore, the final measurement introduces another source of error: a qubit in the $\ket{1}$ state might be read as $\ket{0}$ with a given probability, and vice versa. In this section, we describe the techniques we use to mitigate hardware errors. We also quantify the associated quantum resources associated to both the ideal GGF-ADAPT approach and the associated error mitigation techniques that we implement.

\subsection{Readout errors}
To address the assignment errors introduced during the final measurement, we model the readout as a classical asymmetric noise channel~\cite{readout_mitigation, Maciejewski2020, Nation2021}, characterized by the confusion matrix,
\begin{equation}
  M^{(n)}=\begin{pmatrix}P^{(n)}(0|0)&P^{(n)}(0|1)\\P^{(n)}(1|0)&P^{(n)}(1|1)\end{pmatrix},
\end{equation}
where $P^{(n)}(i|j)$ is the probability of measuring the state $i$ for a qubit $(n)$ prepared in state $j$. We calibrate these matrices experimentally by preparing all qubits in $\ket{0}^{\otimes N_q}$ and in $\ket{1}^{\otimes N_q}$. Assuming uncorrelated readout errors between qubits, we invert the $2\times2$ single-qubit matrices instead of the full $2^{N_q}\times2^{N_q}$ one, and build the inverse of the calibration matrix $M^{-1}=\bigotimes_n\big(M^{(n)}\big)^{-1}$. We apply it to the measured populations of the computational-basis states 
before evaluating any expectation value. The inversion can produce small negative probabilities, which we set to zero before renormalizing the distribution.

\subsection{Particle-number violation}
During the execution of the circuit, the interaction of the qubits with their environment turns the prepared pure state into a mixed state. This decoherence has several origins. Energy relaxation of qubits induces a unidirectional transition from $\ket{1}$ to $\ket{0}$, and dephasing during the circuit execution destroys the relative phases between the computational-basis states~\cite{Nielsen_Chuang_2010}. Imperfect gates add other stochastic errors, such as bit flips, which also alter the sampled wavefunctions. We refer to all these errors as non-coherent. In contrast, gate miscalibrations or cross-talk between qubits can produce unitary errors that do not degrade the purity of the state, but rotate it away from its intended target. We refer to these as coherent errors.

The Hamiltonian and the GGF-ADAPT-VQE ansatz conserve the number of HCBs. Since an occupied HCB orbital is encoded as $\ket{1}$, the particle number is directly associated to the Hamming weight of the available bit strings. Some noise errors change the number of HCBs in the system, providing a direct way to detect them. 
We use symmetry verification~\cite{Low_cost_error_mitigation, McArdle2019} to project the measured state, described by the density matrix $\rho_{\text{exp}}$, onto the correct HCB number with the projector $\hat M_s=\hat M_s^2$, which satisfies $[\hat H,\hat M_s]=0$, so that
\begin{equation}
  \rho_s=\frac{\hat M_s\rho_{\text{exp}}\hat M_s}{\text{Tr}[\hat M_s\rho_{\text{exp}}]}\,.
  \label{eq:rho_s}
\end{equation}
Here, $\rho_s$ is the projected density matrix of the state in the HCB-number-preserving subspace and $\text{Tr}[\hat M_s\rho_{\text{exp}}]=P_{\text{ok}}$ is the probability of finding the system with the correct number of HCBs. The corrected energy becomes, 
\begin{equation}
  \langle\hat H\rangle_{\text{corr}}=\text{Tr}\big[\hat H\rho_s \big]
  =\frac{1}{P_{\text{ok}}}\text{Tr}\big[\hat H\hat M_s\rho_{\text{exp}}\big]\,.
  \label{eq:expectation_corrected}
\end{equation}

To understand which parts of the measured state are removed by this projection, we decompose the experimental density matrix into a particle-number preserving and violating parts,
\begin{equation}
    \rho_{\text{exp}}=P_{\text{ok}}\rho_\text{s}+
    \rho_{\text{p.n.v.}}\,,
    \label{eq:density_dec}
\end{equation}
where $\rho_{\text{p.n.v.}}$ itself 
is a sum of two densities, one that violates the number of particles, 
\begin{equation}
    \rho_{\text{p.n.v}}^{(1)}=(1-\hat M_s)\rho_{\text{exp}}(1-\hat M_s)\,,
    \label{eq:density_viol}
\end{equation}
with contributions from coherent and non-coherent noise. And a second one containing the coherences between the states that preserve the number of HCBs and the rest, 
\begin{equation}
   \rho_{\text{p.n.v}}^{(2)}= (1-\hat M_s)\rho_{\text{exp}}\hat M_s+\hat M_s\rho_{\text {exp}}(1-\hat M_s)\,, 
    \label{eq:density_coherences}
\end{equation}
which is mainly generated by coherent errors. The corrected expectation value removes both densities.

Evaluating $\langle\hat H\rangle_{\text{corr}}$ requires measuring $\hat H$ and $\hat M_s$ simultaneously. This is possible for the diagonal terms of the Hamiltonian, since the projector is also diagonal in the computational basis. Each measured bitstring gives both its energy and HCB number, so Eq.~\eqref{eq:expectation_corrected} becomes a classical filter. Bitstrings with a wrong number of HCBs are discarded, and $P_{\text{ok}}$ is the fraction of accepted shots. 




For the hopping observable, we exploit the structure of $\hat X_A\hat X_B$ and $\hat Y_A\hat Y_B$. In the basis $\{\ket{00}, \ket{01}, \ket{10}, \ket{11}\}_{AB}$, they share the hopping-term $\ket{01}_{AB}$ and $\ket{10}_{AB}$ elements, but have opposite signs between $\ket{00}_{AB}$ and $\ket{11}_{AB}$:
\begin{equation}
  \hat X_A\hat X_B=\begin{pmatrix}0&0&0&1\\0&0&1&0\\0&1&0&0\\1&0&0&0\end{pmatrix}\,,\quad
  \hat Y_A\hat Y_B=\begin{pmatrix}0&0&0&-1\\0&0&1&0\\0&1&0&0\\-1&0&0&0\end{pmatrix}\,.
  \label{eq:XX_YY_matrices}
\end{equation}
By evaluating the combination $\langle\hat X_A\hat X_B\rangle+\langle\hat Y_A\hat Y_B\rangle$, only the $\ket{01}_{AB}$ and $\ket{10}_{AB}$ elements survive. Since coherent noise generates coherences between sectors with different numbers of HCBs, represented by $\rho_{\text{p.n.v}}^{(2)}$, a divergence between the $X$- and $Y$-basis measurements is a clear experimental indicator of the noise from Eq.~\eqref{eq:density_coherences}. The $X/Y$-basis averaging mitigates this error.

However, the populations with a wrong number of HCBs, Eq.~\eqref{eq:density_viol}, remain. We assume that they mainly result from non-coherent errors, so that $\rho_{\text{p.n.v}}^{(1)}$ is diagonal~\cite{Nielsen_Chuang_2010}. Since $\hat X_A\hat X_B$ and $\hat Y_A\hat Y_B$ have a null diagonal, these errors do not contribute to the hopping energy. Therefore, the measured values only need to be rescaled like in Eq.~\eqref{eq:expectation_corrected}, respecting the hopping-terms sign:
\begin{equation}
  \left(\langle\hat X_A\hat X_B\rangle+\langle\hat Y_A\hat Y_B\rangle\right)_{\text{corr}}
  \approx\frac{\langle\hat X_A\hat X_B\rangle_{\text{exp}}+\langle\hat Y_A\hat Y_B\rangle_{\text{exp}}}{P_{\text{ok}}} \,,
  \label{eq:hop_rescale}
\end{equation}

Finally, errors that preserve the number of HCBs, such as dephasing or coherent errors in the applied Givens rotations, remain within the correct HCB sector and cannot be distinguished within our error mitigation strategy.

\subsection{Quantum resources}
\label{sec:cost}

The error-mitigation techniques described above require additional quantum circuits. The GGF-ADAPT-VQE requires $1+4K$ energy evaluations per layer, see Sec.~\ref{sec:ggf}, where the size of the operator pool $K$ is given by the number of HCB states, $D$,
\begin{equation}
    K=\binom{D}{2}\, .
    \label{eq:pool_size}
\end{equation}


The number of circuits per energy evaluation depends on the measurement strategy. With direct summation, all the $\hat X_A\hat X_B$ operators commute with each other and can be measured simultaneously, so an energy evaluation requires only two circuits, one for the diagonal terms and one for the hopping terms, independently of the valence space. A complete layer then costs $N_{\text{circ}}=2(1+4K)$ circuits. 

In the $Z$-basis reconstruction the sign of Eq.~\eqref{eq:sign_rec} requires measuring each hopping observable simultaneously with the projector $\ket{k}\!\bra{k}$ on the remaining qubits. Since the projector does not commute with the respective hopping operators of the other HCB states, in general, each hopping term needs its own rotated circuit, totalling $1+K$ circuits per energy evaluation. However, this overhead disappears for valence spaces with a single HCB or HCB hole, as for all the nuclei studied in this work, \Nuc{6}{Be}, \Nuc{8}{He} and \Nuc{18}{O}. In these cases there is only one configuration $\ket{k}$ of the remaining qubits that can contribute to each hopping term, so the projector is redundant, and $P(01_{AB},k)$ reduces to the two-qubit marginal $P(01_{AB})$. The signs are read from the same $X$-basis circuit used for direct summation, and the reconstruction recovers the minimal cost of two circuits per energy evaluation.

On top of this, readout-error mitigation adds two calibration circuits to every energy evaluation, and the $X$/$Y$ average adds the $Y$-basis circuit. In contrast, post-selection and rescaling the hopping terms rely solely on classical post-processing and do not introduce any additional circuits.

\begin{table}
\begin{ruledtabular}
\begin{tabular}{lcccc}
Setup & Shell (D) & $K$ & Circ./Eval. & Circ./Layer \\
\hline
Direct summation & $p$ ($3$) & 3 & 2 & 26 \\
\shortstack[l]{+ error mitigation}  & $p$ ($3$) & 3 & 5 & 65 \\
Direct summation & $sd$ ($6$) & 15 & 2 & 122 \\
$Z$-basis (General) & $sd$ ($6$) & 15 & 16 & 976 \\
\end{tabular}
\end{ruledtabular}
\caption{Comparison of the quantum circuits (Circ.) per energy evaluation (Eval.) and GGF-ADAPT-VQE layer in a given shell with $D$ HCB orbitals and $K$ pool operators. For the $p$ shell, numbers for the direct summation method, with and without readout-error mitigation and $X$/$Y$-basis averaging. For the $sd$ shell, direct summation and $Z$-basis reconstruction values, both without error mitigation.}
\label{tab:cost}
\end{table}

\begin{table*}
\begin{ruledtabular}
\begin{tabular}{lcccccccc}
Device & Qubits & 1Q error & 2Q error & SPAM & $T_1$ & $T_2$ & 1Q time & 2Q time \\
       &        & (\%)     & (\%)     & (\%) &       &       &         &         \\
\hline
IonQ Forte            & 36 & $0.02$ ($<0.01$)    & $0.44\pm0.17$ & $0.37\pm0.01$ & 100~s        & 1~s          & 130~$\mu$s & 970~$\mu$s \\
IonQ Forte Enterprise 1 & 36 & $0.020\pm0.006$     & $0.88\pm0.22$ & $0.39\pm0.03$ & 188~s        & 0.95~s       & 63~$\mu$s  & 650~$\mu$s \\
Qmio                    & 32 & $0.19\pm0.02$       & $3.25\pm0.29$ & $11.1\pm0.5$  & 53.1~$\mu$s  & 69.3~$\mu$s  & 32~ns      & 464~ns \\
\end{tabular}
\end{ruledtabular}
\caption{Characteristics of the three processors used in this project: number of qubits, one- (1Q) and two-qubit (2Q) gate errors, state-preparation-and-measurement (SPAM) error, thermal relaxation ($T_1$) and coherence ($T_2$) times, and one- and two-qubit gate durations. Values are medians over the daily calibrations~\cite{ionq_forte_system, qmio}. The uncertainties of the gate and SPAM errors are the standard deviations, while coherence times and gate durations are given without uncertainty. 
}
\label{tab:hardware}
\end{table*}

Table~\ref{tab:cost} summarizes the resulting costs for four representative configurations. Without mitigation, moving from the $p$ to the $sd$ shell increases the cost from 26 to 122 circuits per layer, because of the larger operator pool. The complete mitigation protocol used in this work, combining the $Z$-basis reconstruction, readout-error mitigation, and $X$/$Y$ averaging, raises the cost in the $p$ shell to 65 circuits per layer. Finally, Table~\ref{tab:cost} indicates that applying the generic $Z$-basis reconstruction for systems with more than one HCB, or HCB hole, to the $sd$ shell requires 16 circuits per energy evaluation and, therefore, 976 circuits per layer.

\section{Results}
\label{sec:results}

We execute our framework with full optimization loops on two distinct architectures: the IonQ Forte and Forte Enterprise 1 trapped-ion processors~\cite{ionq_forte_system} and the Qmio superconducting processor at CESGA~\cite{qmio}. We study \Nuc{6}{Be} and \Nuc{8}{He} within the $p$ shell with a \Nuc{4}{He} core, and \Nuc{18}{O} within the $sd$ shell with a \Nuc{16}{O} core. \Nuc{6}{Be} has a single proton-HCB, \Nuc{8}{He} two neutron-HCBs, and \Nuc{18}{O} one neutron-HCB. For these three nuclei, the NSM ground state lies entirely in the HCB subspace.

We quantify the accuracy of the prepared states with the relative energy error with respect to the exact HCB ground-state energy, $|E-E_{\text{g.s.}}|/|E_{\text{g.s.}}|$, and with the classical population fidelity,
\begin{equation}
  F=\left(\sum_x\sqrt{P_{\text{sv}}(x)\,P_{\text{exp}}(x)}\right)^2\, ,
  \label{eq:classical_fidelity}
\end{equation}
where the sum runs over all measured bitstrings, $x$. If the state-vector and experimental amplitudes of each bitstring share the same phase, $F$ equals 
the standard state fidelity, the squared overlap between the ideal and experimental wavefunctions.


Table~\ref{tab:hardware} summarizes the main characteristics of the three quantum processor units where we run our simulations: IonQ Forte, IonQ Forte Enterprise 1 for \Nuc{6}{Be} and \Nuc{18}{O}, and Qmio at CESGA for \Nuc{6}{Be} and \Nuc{8}{He}. The one- and two-qubit error columns give the infidelity of single- and two-qubit quantum gates, and the state preparation and measurement (SPAM) accounts for the error introduced during the initial qubit preparation and the final readout. $T_1$ is the thermal relaxation time, $T_2$ the decoherence time, and the last two columns give the duration of one- and two-qubit gates~\cite{Nielsen_Chuang_2010}. All errors are significantly smaller in the trapped ion machines, the 1Q error and SPAM by an order of magnitude. Likewise, the times are also several orders of magnitude longer for the IonQ processors.

We analyse four different executions. In addition to the direct summation and $Z$-basis reconstruction, for each energy evaluation we exactly simulate the state vector of the same circuit, with the same operators and parameters, on an ideal quantum computer. This gives a reference energy, $E_{\text{sv}}$, free of hardware errors and shot noise. Furthermore, we also consider the ideal GGF-ADAPT-VQE, obtained by running the algorithm with exact energies, so that the selected operators and parameters are those of a noiseless hardware run. 

With these references, the total deviation from the exact ground-state energy can be split into three contributions. First, the difference $E_{\text{exp}}-E_{\text{sv}}$ isolates the error of the energy measurement, since both energies correspond to the same circuit. Second, the difference between $E_{\text{sv}}$ and the ideal GGF-ADAPT-VQE measures the cost of the decisions taken with noisy data. Finally, the difference between the ideal GGF-ADAPT-VQE and $E_{\text{g.s.}}$ gives the limitation of the truncated ansatz itself.

We also compare the populations directly, through the fidelity between the post-selected computational-basis distribution and the ideal one. Even a perfect device would give $F<1$ because of the finite number of shots. For many shots, $1-F$ becomes a sum of squared Gaussian fluctuations~\cite{Braunstein1994}, following a $\chi^2$ distribution with $C-1$ degrees of freedom~\cite{Agresti2002}. This statistical infidelity and its standard deviation are therefore given by,
\begin{equation}
  \langle1-F\rangle_{\text{shot}}=\frac{C-1}{4N_{\text{shots}}}\,,\qquad \sigma_{\text{shot}}=\frac{\sqrt{2(C-1)}}{4N_{\text{shots}}} \,,
  \label{eq:shot_infidelity}
\end{equation}
where $C$ is the number of bitstrings occupied in the ideal state.
The fidelity deviation quantifies how far each circuit is from the state vector in units of its own shot noise:
\begin{equation}
    \delta_F=\frac{1-F-\langle1-F\rangle_{\text{shot}}}{\sigma_{\text{shot}}}\,.
    \label{eq:fidelity_deviation}
\end{equation}
For a measurement limited by shot noise, $|\delta_F|\sim 1$, while larger values indicate that population errors are dominated by hardware noise.

We build and simulate the circuits with Qibo~\cite{qibo, qibojit} and transpile them for Qmio with Qiskit~\cite{qiskit}, which also chooses the physical qubits. IonQ compiles the circuits on its servers, and its own hardware error mitigation (debiasing) was disabled.

\subsection{IonQ Forte and Forte Enterprise 1}
\label{sec:res_ionq}

IonQ Forte and IonQ Forte Enterprise 1 both provide 36 physical qubits with all-to-all connectivity. Given their very low SPAM error listed in Table~\ref{tab:hardware}, we do not implement readout-error mitigation. Furthermore, their $T_1$ and $T_2$ times are orders of magnitude longer than the expected total circuit durations derived from the gate times, which are on the order of tens of milliseconds. Likewise, because of the relatively low gate errors in Table~\ref{tab:hardware}, we evaluate the hopping terms only in the rotated $X$ basis, rather than averaging with a $Y$ basis measurement. As a result, we mitigate errors only with the $Z$-basis reconstruction, the classical post-selection of the number of HCBs, and rescaling the hopping terms. For the \Nuc{6}{Be} run, however, the algorithm estimates the energy landscape with the direct summation approach. 

\subsubsection{\texorpdfstring{\Nuc{6}{Be}}{6Be}}
We execute the complete GGF-ADAPT-VQE optimization for \Nuc{6}{Be} on IonQ Forte, with every energy evaluation performed on hardware. We start from the reference state $\ket{100}$, with the proton HCB in the $0p_{3/2}$, $m=\pm3/2$ state of Fig.~\ref{fig:hcb_states}. We run two ADAPT layers.
Including the landscape reconstruction of every operator in the pool, this process amounts to $23$ energy evaluations, each measured with $N_{\text{shots}}=2500$.

\begin{figure}[t]
  \includegraphics[width=\columnwidth]{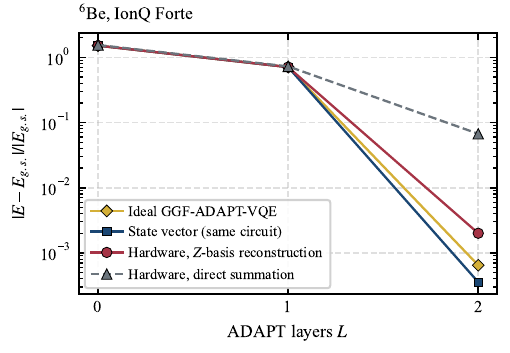}
  \caption{GGF-ADAPT-VQE relative energy error for \Nuc{6}{Be} on IonQ Forte as a function of the number of ADAPT layers. The results compare the ideal GGF-ADAPT-VQE (diamonds), the state-vector energy of the circuits executed on the hardware (squares), and the experimental results with the $Z$-basis reconstruction (circles) and the direct sum of the diagonal and hopping contributions (triangles).}
  \label{fig:be_ionq_traj}
\end{figure}

Figure~\ref{fig:be_ionq_traj} shows the relative error of the ansatz's energy with respect to the exact $E_{\text{g.s.}}$ as a function of the number of ADAPT layers $L$, where $L=0$ is the reference state. 
The noiseless ideal GGF-ADAPT-VQE and the state-vector simulation of the executed circuits are compared with two experimental curves obtained from the $Z$-basis reconstruction and from the direct summation of different contributions from independent circuit executions. 

The energy obtained with the $Z$-basis reconstruction closely follows the state vector, with 
a final relative error of $0.20\%$ after two layers. In contrast, the summation of different circuits gives 
a relative error of $6.7\%$. This difference stems entirely from the evaluation of the hopping energy. By taking its magnitudes from the computational basis, the reconstruction has a much smaller spread with respect to shot noise and can be post-selected, avoiding some of the hardware noise that accumulates in the rotated $X$ basis measurements. This improves the final energy evaluation by an order of magnitude.



\begin{figure}[t]
  \includegraphics[width=\columnwidth]{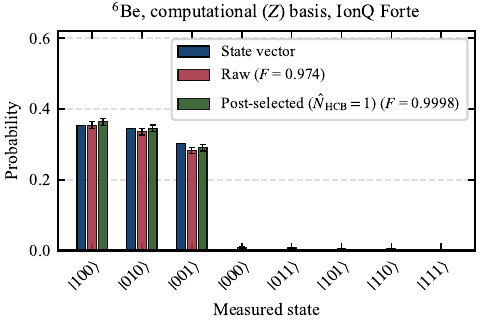}\\[4pt]
  \includegraphics[width=\columnwidth]{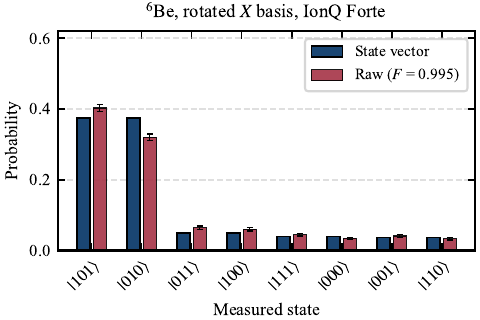}
  \caption{Probability distribution of HCB many-body states of the two-layer \Nuc{6}{Be} state on IonQ Forte, measured in the computational $Z$ basis (top) and the rotated $X$ basis (bottom). The circuit state vector (blue) results are compared to raw hardware measurements (red) and the distribution after particle-number post-selection for $N_{\text{HCB}}=1$ (green). The legend gives the distribution fidelity with the state-vector simulation. Error bars are binomial standard deviations.}
  \label{fig:ionq_dist}
\end{figure}

In both layers, the two experimental runs select the ideal best pool operators, first the one connecting states $0$ and $2$, denoted as $(0,2)$, and then the $(0,1)$ operator. The predicted energy gains deviate from the ideal ones less than the separation between the best candidate and the second one. The parameters obtained from the measured landscapes, $\theta_1=0.5823$ and $\theta_2=-0.7789$, are very close to the noiseless $\theta_1=0.5782$ and $\theta_2=-0.7854$, costing about $2\cdot10^{-4}$~MeV with respect to the minimum of the state-vector landscape of the selected operator. The noisy decisions with the direct summation approach therefore do not degrade the prepared state, and the state-vector energy in Fig.~\ref{fig:be_ionq_traj} lies even below the energy of the ideal two-layer trajectory. 

Figure~\ref{fig:ionq_dist} presents the probability distribution of the optimized final ansatz. The top panel shows the computational basis measurements, comparing the state vector of the executed circuit with the raw measurements and the distribution after HCB-number post-selection. The bottom panel shows the rotated $X$ basis measurements, used for the signs of the hopping terms. The legend also gives the fidelity $F$ of each distribution.
In the computational basis, only a small fraction of the shots break HCB number, and the raw measurements reach a high fidelity $F=0.974$ 
The post-selection removes the incorrect HCB number bitstrings and improves to $F=0.9998$, demonstrating the effectiveness of symmetry-based error mitigation. While in the $X$ basis $F=0.995$, states $\ket{101}$ and $\ket{010}$ are not equally populated,
pointing to coherent noise in the hardware operations. However, this asymmetry does not affect the energy evaluation because only the sign of the hopping term is taken from the $X$ basis in the $Z$-basis reconstruction. 

To summarize, the final error of $0.20\%$ comes mostly from the energy measurement, $E_{\text{exp}}-E_{\text{sv}}$, 
while the noisy decisions have no cost, and the truncated two-layer ansatz contributes only $0.07\%$.

\begin{figure}[t]
  \includegraphics[width=\columnwidth]{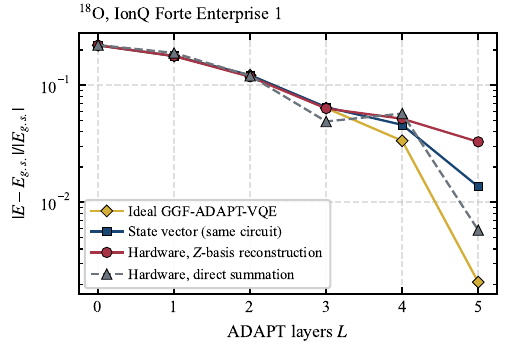}
  \caption{Same as Fig.~\ref{fig:be_ionq_traj} for \Nuc{18}{O} on IonQ Forte Enterprise 1.}
  \label{fig:o18_traj}
\end{figure}

\subsubsection{\texorpdfstring{\Nuc{18}{O}}{18O}}

\begin{figure*}
  \includegraphics[width=\textwidth]{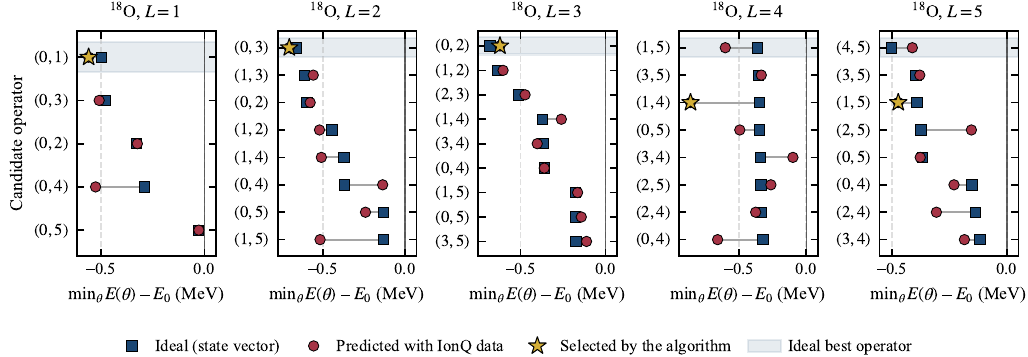}
  \caption{Energy gain $\min_\theta E(\theta)-E_0$ promised by each candidate operator at each layer $L$ of the \Nuc{18}{O} optimization on IonQ Forte Enterprise 1, comparing the state vector (blue squares) and hardware (red circles) results. The yellow star marks the operator selected by the algorithm, and the shaded light blue bands the ideal best operator for each GGF-ADAPT-VQE layer.}
  \label{fig:o18_ranking}
\end{figure*}

We test the framework in a larger valence space, executing GGF-ADAPT-VQE for \Nuc{18}{O} on the IonQ Forte Enterprise 1 system. This nucleus contains a single neutron HCB in the $sd$ shell. The optimization starts from the reference state $\ket{100000}$, with the neutron HCB in the $0d_{5/2}$, $m=\pm5/2$ state, and run five ADAPT layers. 
We measure every circuit with $N_{\text{shots}}=2000$. 
We simplify the operator pool by neglecting operators that connect two fully empty or occupied states, which leaves 5, 8, 13, 13, and 14 candidates, from the $K=15$ pool, in the first five layers, leading to $218$ energy evaluations. We executed the first four layers in a single run, and the fifth layer in a later session, resuming the algorithm from the stored four-layer circuit and its measured energy.

Figure~\ref{fig:o18_traj} shows the ADAPT trajectory for the two noiseless references and the two hardware evaluations discussed for Fig.~\ref{fig:be_ionq_traj}. The energies measured with the $Z$-basis reconstruction closely reproduce the state-vector energy of the executed circuits in the first four layers, whereas at the fifth layer the measured energy is clearly higher. In turn, the direct summation energy deviates further from the state-vector measurements both above and below. This reflects the larger statistical spread of this evaluation, which is more sensitive to the circuit noise degradation. At the fifth layer, the direct summation energy is closer to $E_{\text{g.s.}}$ than the energy of the circuit state vector, and indication this approach is not variational, as discussed in Sec.~\ref{sec:measurement}.

The comparison with the ideal GGF-ADAPT-VQE shows the effect of the decisions taken with noisy data. In the first three layers, the state-vector energy of the executed circuits lies very close to the ideal trajectory, which means that the hardware run builds almost equivalent circuits to the ideal algorithm. At the fourth layer, however, the state-vector energy is clearly above the ideal GGF-ADAPT-VQE one. Therefore, the circuit built at this layer differs from the ideal one, a deviation that persists at the fifth layer, where the state-vector energy is over 1\% above the exact ground state. 

Figure~\ref{fig:o18_ranking} shows how the operators are selected. For each layer and candidate operator, it shows the energy gain $E(\theta_{\text{min}})-E_0$ relative to the energy $E_0$ at the start of the layer. The gain predicted from the landscape measured on the hardware (circles) is compared with the ideal one obtained from the state-vector simulation of the quantum circuits (squares). The algorithm selects the candidate with the lowest predicted minimum (star), while the ideal choice is the one with the lowest minimum from the state-vector simulation (band).

In the first three layers, the algorithm selects the ideal operator. Their parameters differ by less than $0.02$~rad from the ideal ones, with minor energy losses below $4\cdot10^{-4}$~MeV. At the fourth layer, however, Fig.~\ref{fig:o18_ranking} highlights that the minima of its first eight candidates lie within $0.04$~MeV, and all of them move pairs towards qubits $4$ and $5$, which encode the $0d_{3/2}$ orbital. These HCB states have a pair energy $g_{AA}$ $12$~MeV above the other orbitals---twice the $6$~MeV gap between the $0d_{3/2}$ and $0d_{5/2}$ orbitals---so small population errors largely impact the energy, making the prediction quite sensitive to noise. On hardware, the predicted minimum of $(1,4)$ is $0.53$~MeV too deep, placing it ahead of the ideal best operator, $(1,5)$. 
Likewise, at the fifth layer, the best candidate is $(4,5)$, 
but noise shifts the predicted minima and the algorithm selects $(1,5)$ instead. This costs $0.11$~MeV with respect to $(4,5)$, while its parameter selection costs less than $0.01$~MeV.

The largest contribution to the final error comes from the measurement of the final ansatz, as illustrated by the difference between the $Z$-basis reconstruction and the state-vector energy for the last layer in Fig.~\ref{fig:o18_traj}.
This difference accounts for about $60\%$ of the deviation from the ideal algorithm, and we have checked with Eq.~\eqref{eq:Erec_expansion} for the $1835$ post-selected shots that it is much larger than the error expected from shot noise. In fact, it mainly originates from the diagonal energy. 
Even though the post-selected fidelity is $F=0.992$, the hardware places $2\%$ too much population in the two $0d_{3/2}$ qubits, which lie about $12$~MeV above the other states. 
This deviation can only be addressed by mitigating the hardware errors that misallocate the population among the HCB states.


Altogether, the final measured energy 
shows a relative error of $3.3\%$. This arises from the decisions taken with noisy data on the fourth and fifth layers, and even more so, from the measurement of the five-layer energy. Both errors are amplified by the high energy of the $0d_{3/2}$ pairs. In contrast, the ansatz truncation error of the five GGF-ADAPT-VQE layers is only $0.2\%$.

\subsection{Qmio}
\label{sec:res_qmio}

Table~\ref{tab:hardware} indicates that Qmio has sizeable error rates. Given the 
$3.25\%$ two-qubit gate error and the 
$11.1\%$ SPAM error metrics, we apply all the error-mitigation techniques of Sec.~\ref{sec:mitigation}: readout error, HCB number post-selection, $X$/$Y$-basis averaging and rescaling of the hopping terms, in addition to the $Z$-basis reconstruction. To benchmark with IonQ Forte for \Nuc{6}{Be}, we also use $N_{\text{shots}}=2500$. Here the algorithm evaluates the energy with the $Z$-basis reconstruction, taking the signs from the average of the $X$ and $Y$ bases. When $|\langle\hat X_A\hat X_B\rangle+\langle\hat Y_A\hat Y_B\rangle|<0.05$, we set the corresponding hopping term to zero because the sign cannot be distinguished from noise.

\subsubsection{\texorpdfstring{\Nuc{6}{Be}}{6Be}}

\begin{figure}[b]
  \includegraphics[width=\columnwidth]{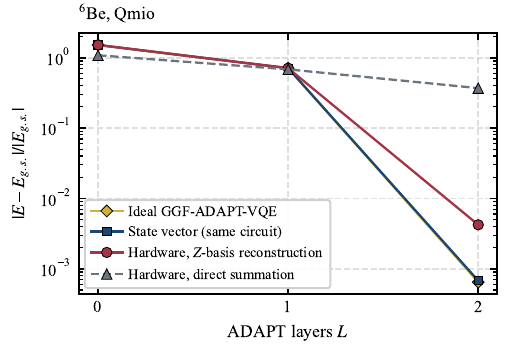}
  \caption{Same as Fig.~\ref{fig:be_ionq_traj} for \Nuc{6}{Be} on Qmio.}
  \label{fig:be_qmio_traj}
\end{figure}

To compare both processors, we execute the complete two-layer GGF-ADAPT-VQE optimization for \Nuc{6}{Be} on Qmio with the same $23$ energy evaluations as on IonQ Forte, starting from the same reference state $\ket{100}$. In this case, we apply the full error-mitigation protocol.
The $Z$-basis measurement of the reference state in this run was anomalous, so for this point we use the $Z$-basis counts of a separate measurement of the same state on Qmio with $1000$ shots. This affects the $L=0$ direct-summation energy and populations in Figs.~\ref{fig:be_qmio_traj} and~\ref{fig:hcb_sectors}, but not the energy used by the algorithm.

Figure~\ref{fig:be_qmio_traj} shows the ADAPT trajectory for the two hardware evaluations and the two noiseless references discussed in Fig.~\ref{fig:be_ionq_traj}. Here, the state-vector energy of the executed circuits follows the ideal GGF-ADAPT-VQE at both layers. The final circuit has a state-vector energy 
only $0.07\%$ away from the ideal two-layer result, so the decisions of the noisy algorithm have a negligible cost. Despite the much higher error rates of Qmio, the predicted minima deviate from the state-vector ones by much less than the separation between the best candidate and the second one, so that the algorithm selects the ideal best operator in both layers. The selected parameters are also close to the optimal ones. 
Figure~\ref{fig:be_qmio_traj} also highlights that the main error comes from the experimental evaluation of the energy. While the $Z$-basis reconstruction 
keeps the relative error at $0.42\%$, direct summation 
shows a relative error of $37\%$, making it unusable on this device.

 \begin{figure}
  \includegraphics[width=\columnwidth]{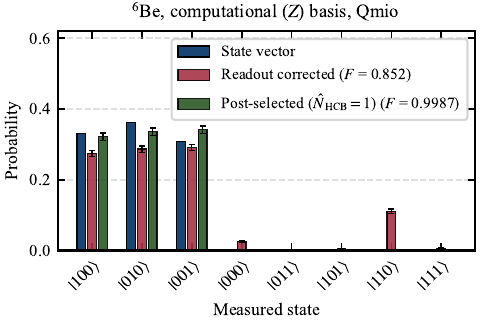}\\[4pt]
  \includegraphics[width=\columnwidth]{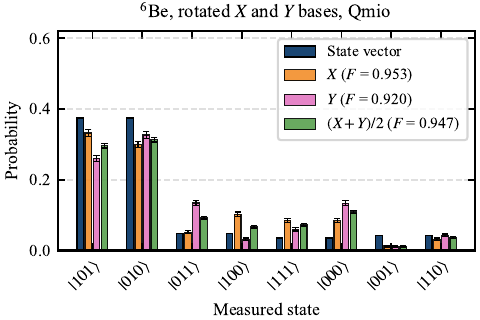}
  \caption{Same as Fig.~\ref{fig:ionq_dist} for \Nuc{6}{Be} on Qmio. The top panel also shows the many-body HCB probability distribution for the readout-corrected measurements (red bars), and the bottom panel, the distribution for the rotated $X$ (orange) and $Y$ (pink) bases and their average (green).}
  \label{fig:be_qmio_dist}
\end{figure}


Figure~\ref{fig:be_qmio_dist} shows the populations of the final ansatz, with readout-corrected counts and, in the bottom panel, with both rotated bases and their average. For this circuit, the state vector distributes the HCB among the three computational basis states, with populations $0.33$ in $\ket{100}$, $0.36$ in $\ket{010}$, and $0.31$ in $\ket{001}$, and the $X$ and $Y$ bases populations are identical. In the computational basis, $15\%$ of the readout-corrected shots have the wrong number of HCBs, and the fidelity is only $F=0.852$. After post-selection, it reaches $F=0.9987$, with the three populations having fluctuations of about $0.03$ from the state vector simulation.

In the rotated bases, the fidelities are $F=0.953$ in the $X$ basis, $F=0.920$ in the $Y$ basis, and $F=0.947$ for their average. Two different effects appear. The dominant states, $\ket{101}$ and $\ket{010}$, should have the same population, $0.37$, but are measured with $0.33$ and $0.30$ in the $X$ basis and with $0.26$ and $0.33$ in the $Y$ basis. As on IonQ Forte, these asymmetries point to coherent errors. The effect of non-coherent noise becomes visible in the averaged distribution, which eliminates the asymmetry, but gives reduced populations $0.30$ and $0.31$ for $\ket{101}$ and $\ket{010}$. 
The $Z$-basis reconstruction avoids this attenuation by taking only the signs from these bases. 

To summarize, the decisions taken with noisy data on Qmio have a negligible cost, 
so the final error of $0.42\%$ comes mostly from the energy measurement. 

\subsubsection{\texorpdfstring{\Nuc{8}{He}}{8He}}

We push the limits of the noise mitigation framework on Qmio by simulating \Nuc{8}{He} with three GGF-ADAPT-VQE layers. The optimization consists of $32$ energy evaluations starting from the reference state $\ket{110}$, with the two neutron HCBs filling the two  $0p_{3/2}$ HCBs, with $m=\pm3/2$ and $m=\pm1/2$, of Fig.~\ref{fig:hcb_states}. 

\begin{figure}[t]
  \includegraphics[width=\columnwidth]{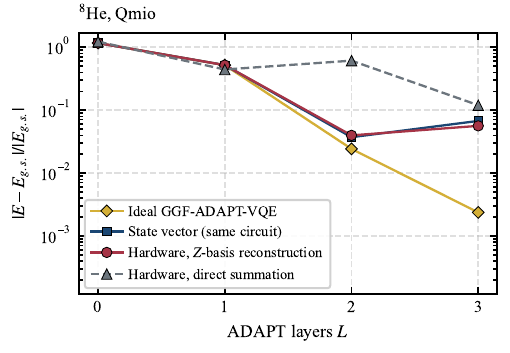}
  \caption{Same as Fig.~\ref{fig:be_ionq_traj} for \Nuc{8}{He}.}
  \label{fig:he_traj}
\end{figure}

Figure~\ref{fig:he_traj} shows the ADAPT trajectory of the two ideal and two experimental executions, as in Figs.~\ref{fig:be_ionq_traj},~\ref{fig:o18_traj}, and~\ref{fig:be_qmio_traj}. The ideal GGF-ADAPT-VQE run reaches a subpercent accuracy for this nucleus. Also, the $Z$-basis reconstruction closely reproduces the state-vector energy of the executed circuits at all layers. In contrast, direct summation does not provide a reliable energy at any layer. It deviates strongly from the state-vector simulations of the circuits, with a relative error of $61\%$ at the second layer. 

\begin{figure}[b]
  \includegraphics[width=0.95\columnwidth]{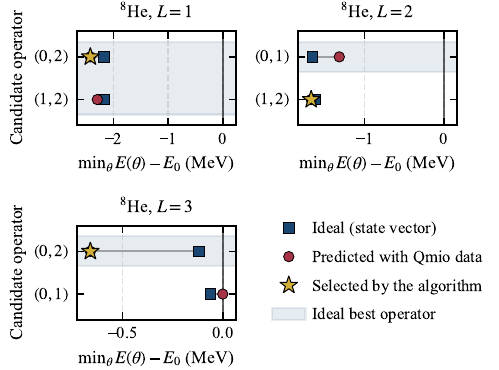}
  \caption{Same as Fig.~\ref{fig:o18_ranking} for \Nuc{8}{He} on Qmio.}
  \label{fig:he_ranking}
\end{figure}

\begin{figure*}
  \includegraphics[width=\textwidth]{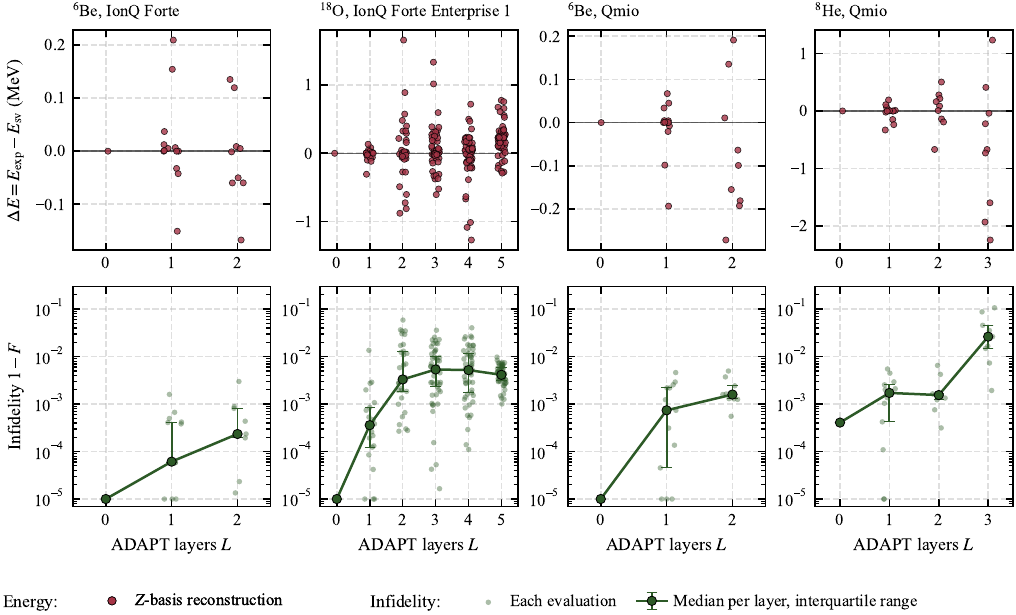}
  \caption{Degradation of the four hardware executions with the number of ADAPT layers $L$. Top: energy error $\Delta E=E_{\text{exp}}-E_{\text{sv}}$ of every energy evaluation (red circles) with the $Z$-basis reconstruction. Bottom: infidelity $1-F$ of the post-selected populations with respect to the state-vector result of the same quantum circuit (small shaded green circles), on a logarithmic scale, together with the median per layer (big green circles) and its interquartile range (green bars). Infidelities below $10^{-5}$ are shown at $10^{-5}$.}
  \label{fig:hardware_degradation}
\end{figure*}

Nonetheless, Fig.~\ref{fig:he_traj} also highlights that the $Z$-basis measured energy after the third layer shows a $5.6\%$ relative error with respect to the exact gound state, which is higher than the $4.0\%$ relative error obtained after two layers. Since these results are very close to the state-vector simulation of the executed circuit, this increase is not a failure of the energy measurement, but of the circuit selected by the algorithm at the third layer. 

Figure~\ref{fig:he_ranking} illustrates why the energy increases at the third layer, by examining the selection of operators and parameters. At the first layer, both operators are equivalent. At the second layer, the two $(0,1)$ and $(1,2)$ pool candidates are almost degenerate in the state-vector simulations. 
The noisy execution underestimates the first energy 
and overestimates the second, 
so the algorithm selects the slightly suboptimal $(1,2)$ operator. The underestimation comes mainly from wrongly-measured hopping signs in the probes of $(0,1)$---with the correct signs, the algorithm would have selected $(0,1)$. At the third layer, the algorithm selects the correct operator, but its predicted minimum is $0.53$~MeV too deep.

The trajectory of Fig.~\ref{fig:he_traj} shows which of these decisions matter the most. Up to the second layer, the impact of the wrong choice of $(1,2)$ is relatively mild, because the state-vector and ideal GGF-ADAPT-VQE energies are relatively close.
The problem lies in the selection of the third layer's parameter. The reconstructed energy landscape is distorted by the noisy energy measurements, and the algorithm selects a suboptimal parameter responsible for the energy increase at the third layer in Fig.~\ref{fig:he_traj}. This loss results from both incorrect hopping signs and misdistributed populations. For the present protocol on Qmio, these errors establish a practical depth limit of two ADAPT layers.

\subsection{Comparison of hardware executions}
\label{sec:res_comparison}

We now compare the four hardware executions discussed in Secs~\ref{sec:res_ionq} and~\ref{sec:res_qmio}. 
We consider the energy error, the fidelity of the post-selected populations, the preservation of the number of HCBs, and the distance of the final state from the state-vector result relative to the expected shot-noise fluctuations. Together, these metrics allow us to distinguish statistical measurement uncertainty from errors introduced by hardware.

\begin{figure*}
  \includegraphics[width=\textwidth]{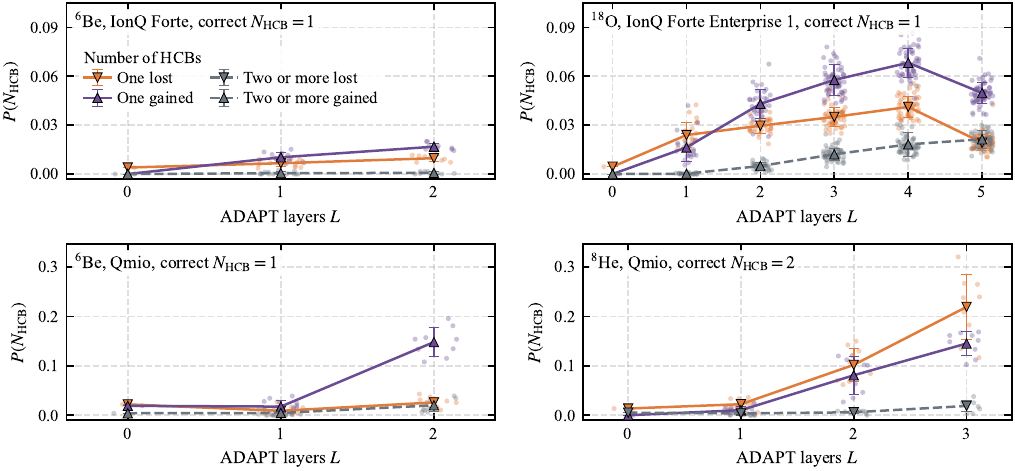}
  \caption{Probability of measuring an incorrect number of HCBs before post-selection as a function of the number of ADAPT layers $L$, for the \Nuc{6}{Be} ($N_{\text{HCB}}=1$) executions on IonQ Forte (top left) and Qmio (bottom left) and the \Nuc{18}{O} ($N_{\text{HCB}}=1$, top right) and \Nuc{8}{He} ($N_{\text{HCB}}=2$, bottom right) executions. The results are for one HCB gained (blue triangles) or lost (orange down triangles) and more than one HCBs gained (grey triangles) or lost (grey down triangles). The shaded points indicate each evaluation and the symbols the mean values per layer with one standard deviations given as error bars.}
  \label{fig:hcb_sectors}
\end{figure*}

Figure~\ref{fig:hardware_degradation} compares the absolute energy errors and the infidelity $1-F$ of the post-selected HCB populations, for the for the $Z$-basis reconstruction with respect to the state-vector simulations, as a function of the number of layers. 
For each layer, Fig.~\ref{fig:hardware_degradation} shows the median and interquartile range of the measured infidelities. 

In general, both the energy errors and infidelities increase with the number of layers. Figure~\ref{fig:hardware_degradation} shows especially pronounced degradations at the second and third layers for \Nuc{18}{O} (second-left top and bottom panels) 
and at the third layer for \Nuc{8}{He} (first right top and bottom panels). An exception is the fifth layer of \Nuc{18}{O}, where both quantities and their spread decrease. This behaviour coincides with the fifth-layer measurements having been performed in a separate session, under potentially different hardware calibration conditions. Comparing the different platforms, for \Nuc{6}{Be} on IonQ Forte (first left top and bottom panels), the energy errors obtained from the $Z$-basis reconstruction remain below $0.21$~MeV. On Qmio (second right top and bottom panels), the same \Nuc{6}{Be} circuits show larger energy errors of up to $0.27$~MeV with the $Z$-basis reconstruction, and a median infidelity of $1.6\cdot10^{-3}$ at the second layer, seven times larger than on IonQ Forte.




Figure~\ref{fig:hcb_sectors} examines how the hardware preserves the number of HCBs throughout the circuits. For each evaluation, we classify the measured shots before post-selection according to their number of HCBs, and Fig.~\ref{fig:hcb_sectors} shows the fraction of shots with one HCB gained (blue) or lost (orange), and two or more HCBs gained or lost (grey). Since all circuits are built from Givens rotations that preserve HCB number, any shot with an incorrect value results from hardware noise. Consequently, the probability of measuring the correct number of HCBs is also the fraction of shots retained by post-selection.

HCB-number conservation breaks down on both processors and generally increases with circuit depth. Figure~\ref{fig:hcb_sectors} shows that on the IonQ processors the probability of measuring the correct number decreases from $0.996$ for the reference state to a median of $0.973$ after two layers for \Nuc{6}{Be} (top left panel), and to $0.874$ after four layers for \Nuc{18}{O} (top right panel). The most common error is to gain one HCB. The fifth layer of \Nuc{18}{O}, executed in a later session, retains a larger fraction of $0.911$. 

Figure~\ref{fig:hcb_sectors} also indicates that on Qmio, the probabilities of finding the correct number of HCBs are lower than for IonQ. They drop to $0.80$ after two layers for \Nuc{6}{Be} (bottom left panel), and to $0.81$ and $0.61$ after two and three layers for \Nuc{8}{He} (bottom right panel), respectively. As for IonQ, in all executions, shots leaving the correct subspace predominantly end up in sectors with one HCB more or one less. 
A violation by two units requires at least two errors in the same shot, a higher-order process.

Finally, after post-selection, the HCB number is corrected, and the remaining error is an incorrect distribution of the population. This misdistribution remains as the main source of error and directly affects the reconstructed energy.


\begin{table*}
\begin{ruledtabular}
\begin{tabular}{lccccccc}
Run & $L$ & $C$ & $N_{\text{shots}}$ & $1-F$ & $\delta_F$ & $|E-E_{\text{g.s.}}|/|E_{\text{g.s.}}|$ & $E-E_{\text{sv}}$ (MeV) \\
\hline
\Nuc{6}{Be}, IonQ Forte              & 2 & 3 & 2435 & $1.9\cdot10^{-4}$ & $-0.1$ & $0.20\%$ & $0.005$ \\
\Nuc{18}{O}, IonQ Forte Enterprise 1 & 5 & 6 & 1835 & $7.5\cdot10^{-3}$ & $15.9$ & $3.3\%$  & $0.230$ \\
\Nuc{6}{Be}, Qmio                    & 2 & 3 & 2132 & $1.3\cdot10^{-3}$ & $4.6$  & $0.42\%$ & $0.011$ \\
\Nuc{8}{He}, Qmio                    & 2 & 3 & 2060 & $1.6\cdot10^{-3}$ & $5.8$  & $4.0\%$  & $0.009$ \\
                                     & 3 & 3 & 1401 & $1.7\cdot10^{-2}$ & $45.5$ & $5.6\%$  & $-0.038$ \\
\end{tabular}
\end{ruledtabular}
\caption{Number of ADAPT layers $(L)$, HCB many-body states occupied by the ideal state (C), number of post-selected shots ($N_{\text{shots}}$), infidelity ($1-F$), fidelity deviation ($\delta_F$) from Eq.~\eqref{eq:fidelity_deviation}, relative error of the energy measured with the $Z$-basis reconstruction with respect to the exact one (seventh column) and energy difference with respect to the state-vector energy $E_{\text{sv}}$ of the same quantum circuit (eighth column) for the four executions discussed in this work (first column).}
\label{tab:shotnoise}
\end{table*}

Table~\ref{tab:shotnoise} compares the infidelity $1-F$ of the final state of each $Z$-basis reconstruction execution with the expected shot-noise fluctuations calculated using Eqs.~\eqref{eq:shot_infidelity}. For \Nuc{6}{Be} on IonQ Forte, the small fidelity variation $\delta_F$ indicates that the infidelity of the final state is the statistical one expected from shot noise. 
Meanwhile, for  \Nuc{6}{Be} executed on Qmio, the measured infidelity is $4.6\,\sigma_{\text{shot}}$. For the remaining executions the hardware infidelity is also dominant: it amounts to $15.9\,\sigma_{\text{shot}}$ for \Nuc{18}{O} executed on IonQ Forte Enterprise 1, and $5.8\,\sigma_{\text{shot}}$ and $45.5\,\sigma_{\text{shot}}$ for the two and three-layer \Nuc{8}{He} states ran on Qmio. The latter large deviation accompanies the collapse of the state, with sizeable energy errors 
and only $56\%$ of the final-state shots with the correct number of HCBs. 

The last two columns in Table~\ref{tab:shotnoise} show that, except for \Nuc{18}{O}, the measured energy of the final state is very close to the state-vector one of the same circuit, so the relative error with respect to exact energy is mainly due to the operators and parameters selected.
Although post-selection removes shots that give incorrect HCB numbers, errors that preserve the number of HCBs accumulate with circuit depth and propagate to the measured energies. Together with the incorrect signs of the hopping terms for \Nuc{8}{He} measurements, they cause the selection of suboptimal operators and parameters, as discussed in Figs.~\ref{fig:o18_ranking} and~\ref{fig:he_ranking}.



\section{Conclusions and outlook}
\label{sec:conclusions}

In this work, we implement the GGF-ADAPT-VQE to find the ground state of \Nuc{6}{Be}, \Nuc{8}{He}, and \Nuc{18}{O}, described by the NSM projected onto the pair subspace, on the IonQ Forte and IonQ Forte Enterprise 1 processors, and the noisier Qmio at CESGA. 

The GGF approach selects the operators by their direct impact on the energy and fixes their parameters from the reconstructed landscape, avoiding multi-parameter optimization loops. 
The $Z$-basis reconstruction of the hopping energy takes the magnitudes of all energy contributions from a single computational-basis measurement and only the signs from a rotated basis, reducing the energy error. We combine this with readout-error mitigation, HCB post-selection, $X/Y$-basis averaging, and a rescaling of the hopping terms. 

The executions on the IonQ Forte trapped-ion processor demonstrate the potential of low-noise quantum hardware. For \Nuc{6}{Be}, the algorithm selects the optimal operators 
and it prepared an ansatz only $0.04\%$ above the exact energy in state-vector simulations. Using only the $Z$-basis reconstruction and post-selection, we measure the energy with a relative error of $0.20\%$, whereas the direct summation approach gives a $6.7\%$ relative error. 
The post-selected populations of this run lie close to the shot-noise floor. 

For \Nuc{18}{O} our algorithm requires six qubits in an IonQ processor. With five ADAPT layers we obtain 
a relative error of $3.3\%$.
While in the first four layers the measured energies are very close to the state-vector ones, the last one deviates mainly because of noise that preserves the number of HCBs but misdistributes them among the many-body HCB states. Here, the error is well beyond the shot-noise expectation.


The executions on the Qmio superconducting processor highlight the challenges of noisier hardware, and here we combine all our noise mitigation techniques. For \Nuc{6}{Be}, Qmio also selects the ideal operators, and the $Z$-basis reconstruction measures the final energy with a $0.42\%$ relative error---direct summation deviates as much as $37\%$. The higher noise of the device reduces the fraction of measurements that preserve the number of HCBs to $0.80$ compared to $0.97$ on IonQ Forte. In this case, the infidelity of the post-selected populations is much larger than the statistical one expected from shot noise.

For \Nuc{8}{He}, the $Z$-basis reconstruction recovers the physical signal and yields stable convergence up to the second ADAPT layer, with a $4.0\%$ relative error, which is still doninated by hardware noise. At the third layer, however, the accumulated noise distorts the measured energy landscape. Although the algorithm still selects the correct operator, the optimized parameter is suboptimal and raises the energy above that of the second layer, setting a practical limit for this protocol on Qmio.



Our results also delimit the scope of the approach. The two-circuit cost of the $Z$-basis reconstruction holds for nuclei with a single HCB or HCB hole. In general, the sign measurement requires one circuit per hopping term, which raises the cost of a generic $sd$-shell nucleus from $122$ to $976$ circuits per layer. Also, the reconstruction 
cannot detect errors that preserve the number of HCBs, such as dephasing or population misdistributions. 

Looking ahead, several avenues emerge. A natural next step is to extend the framework beyond nuclei with only neutrons or protons, by incorporating proton-neutron correlations, which can be included in the HCB mapping of open-shell nuclei through improved quasiparticle Hamiltonians~\cite{improved_quasiparticle_nuclear_hamiltonians}. On the other hand, the simplified pair Hamiltonian can also be studied with alternative state-preparation methods, such as digital quantum annealing~\cite{COSTA2026140042, COSTA_Annealing_full_fermionic} or parametrized adiabatic evolution~\cite{parametrized_adiabatic}. Extending our algorithm and error mitation techniques to nuclear excited states~\cite{seara2026variational} is another important direction. 

Within GGF-ADAPT-VQE, it would also be interesting to combine both estimators, reconstructing the energy landscapes from the sum of the different contributions and measuring the energy at the selected parameters with the $Z$-basis reconstruction, to reduce the number of circuits. The landscape reconstruction can also be improved at a small cost by measuring, for every candidate operator, the energy at its predicted minimum. These additional evaluations would improve the fit around each minimum and could avoid the suboptimal operators. 
Moreover, since our IonQ executions were performed without the hardware-level mitigation offered by the provider, and the dominant residual error after post-selection is systematic, it would be worth studying the debiasing technique available on IonQ hardware~\cite{Maksymov2023symmetrization}. 

Beyond the pair subspace, the ultimate goal remains the simulation of heavier nuclei with the nucleonic NSM. Making these demanding executions viable will rely on hardware-algorithm co-design, tailoring the algorithms to the topology and noise profile of the available hardware and combining them with error-mitigation strategies such as those presented here.

\acknowledgments

The authors thankfully acknowledge the quantum computing resources provided by IonQ and Qmio, and the technical support provided by CESGA (FI-2026-2-0062).
This research project was made possible through the access granted by the Galician Supercomputing Center (CESGA) to its Qmio quantum computing infrastructure with funding from the European Union, through the Operational Programme Galicia 2014-2020 of ERDF\_REACT EU, as part of the European Union's response to the COVID-19 pandemic.

This work has been financially supported by the Ministry of Economic Affairs and Digital Transformation of the Spanish Government through the QUANTUM ENIA project call – Quantum Spain project, and by the European Union through the Recovery, Transformation and Resilience Plan – NextGenerationEU within the framework of the Digital Spain 2026 Agenda; and by MCIN/AEI/10.13039/501100011033 from the following grants: PID2023-147112NB-C22 and CEX2024-001451-M to the “Unit of Excellence María de Maeztu 2025-2031” award to the Institute of Cosmos Sciences. 
Additional support is provided by the Generalitat de Catalunya (AGAUR) through grant 2025 SGR 00478.
E.C. acknowledges funding by the European Union, supported by the EuroHPC Joint Undertaking and its members under the Grant Agreement Nº 101159808, including top-up funding by the Ministry for Digital Transformation and the Civil Service of the Spanish Government. J.A.F was supported by the Departament de Recerca i Universitats de la Generalitat de Catalunya, and cofunded by the European Social Fund Plus, through the FI-STEP grant (2025 STEP 00344). K.G.L. acknowledges funding by the Ministerio de Ciencia, Innovación y Universidades through FPU Grant No. FPU23/02793.

\bibliographystyle{apsrev4-2}
\bibliography{references}

\end{document}